\documentclass[9pt,twocolumn,twoside]{opticajnl}
\journal{opticajournal} 

\setboolean{shortarticle}{true}

\usepackage{lineno}

\title{Electrorefraction in $InAs/In(Ga)As$ quantum dots: Comparison between non-intentionally doped and p-doped barriers}

\author[1, 2]{Chuan Zhong}
\author[3]{Winnie N. Ye}
\author[4, 5]{Frédéric Grillot}
\author[6]{Frank H. Peters}
\author[7]{Alina Karabchevsky}
\author[1, *]{Nicolás Abadía}

\affil[1]{Xtreme Photonics Lab, School of Physics and Astronomy, Cardiff University, Cardiff, Wales CF24 3AA, UK}
\affil[2]{Department of Electrical and Computer Engineering, University of California Santa Barbara, Santa Barbara, California 93106, USA}
\affil[3]{Silicon Micro/NanoPhotonics Laboratory, Carleton University, 1125 Colonel By Drive, Ottawa, Ontario K1S 5B6, Canada}
\affil[4]{Laboratoire Traitement et Communication de l'Information, Télécom Paris, Institut Polytechnique de Paris, Palaiseau 91120, France}
\affil[5]{Centre d’Optique, Photonique et Lasers, Université Laval, Ville de Québec, Québec G1V 0A6, Canada}
\affil[6]{Tyndall National Institute, University College Cork, Cork T12 R5CP, Ireland}
\affil[7]{School of Electrical and Computer Engineering, Ben-Gurion University of the Negev, Beer-Sheva 8410501, Israel}
\affil[*]{abadian@cardiff.ac.uk}

\begin{abstract}
This work investigates, for the first time, the feasibility of employing quantum dots $(QDs)$ as the active medium in photonic phase shifters. The electrorefraction effect in $InAs/In(Ga)As$ $QDs$ using non-intentionally doped $(NID)$ and p-doped barriers was investigated to compare their performance for photonic phase shifters. The study indicates that the combination of the quantum-confined Stark effect $(QCSE)$ and carrier depletion effects in the sample with p-doped barriers resulted in $2.2\times \: - \: 6.8\times$ increase in the effective index change $(\Delta n_{eff})$ in the low-absorption spectral region of the O-band, from $21 \: ^\circ\mathrm{C}$ to $100 \: ^\circ\mathrm{C}$, when compared to the sample with $NID$ barriers. The maximum $\Delta n_{eff}$ is $\sim 1.7 \times 10^{-4}$. The stacks were further compared using the figure of merit, $FoM = \mid \Delta n_{eff} \mid \cdot \kappa^{-1}(10 \: V)$, defined as the ratio of $\Delta n_{eff}$ for a $9 \: V$ reverse bias voltage swing to the extinction coefficient at  $10 \: V$ reverse bias voltage $\kappa(10 \: V)$. The sample with p-doped barriers demonstrated more than $2.2\times$ increase in the $FoM$ at wavelengths above $1340 \: nm$ at $21 \: ^\circ\mathrm{C}$, $50 \: ^\circ\mathrm{C}$, $75 \: ^\circ\mathrm{C}$, and $100 \: ^\circ\mathrm{C}$ when compared to the sample with $NID$ barriers.
\end{abstract}

\setboolean{displaycopyright}{false} 

\begin{document}

\maketitle

\section{Introduction}
Phase shifters are critical components in photonic integrated circuits, enabling high-speed optical interconnects. Conventional platforms, such as silicon ($Si$), lithium niobate ($LiNbO_3$), and $III-V$ semiconductors, have different trade-offs, including cost, footprint, insertion loss, volume, and modulation efficiency \cite{rahim2021, witzens2018high, Powell2022}.

Additionally, the mentioned material platforms excel in specific devices; for example, the $Si$ platforms are generally suitable for passive devices with low propagation losses, the $LiNbO_3$ platform is widely used for modulators, and the $III-Vs$ platforms can produce high-efficiency lasers. However, no platform can address all stringent device requirements.

A solution that underpins scalability is the monolithic integration of different material systems into the $Si$ platform \cite{rahim2021, 10.1063/5.0052700}. A recent trend is to integrate active devices based on $QDs$ into the $Si$ platform due to their tolerance to crystal defects and temperature compared to quantum wells or bulk materials \cite{Wei2023, 10.1063/1.5021345}.

$InAs/In(Ga)As$ $QDs$ are widely studied for lasers \cite{doi:10.1021/acsphotonics.1c00707} and photodetectors \cite{Wan2017} due to their three-dimensional confinement, reduced temperature sensitivity, tolerance to crystal defects \cite{10.1063/1.5021345} and optical feedback \cite{8626440}. Some recent papers have reported on the $QCSE$ in $QDs$ for electroabsorption modulators \cite{Mahoney2022}. However, there is no research on the use of $QDs$ for phase shifters.

By contrast, $Si$ phase shifters are widely used. They rely on the weak plasma dispersion effect, achieving modest effective index changes ($\Delta n_{eff} \: \sim \: 10^{-4}$) that result in large footprints, low bandwidth, and high power consumption \cite{rahim2021}. On the other hand, they are compatible with the complementary metal–oxide–semiconductor $(CMOS)$ fabrication process, low-cost, and scalable. Another widely used material is $LiNbO_3$, which has a strong linear electro-optic effect (Pockels effect) and can produce highly efficient phase shifters. Nevertheless, $LiNbO_3$ is not $CMOS$-compatible and requires hybrid/heterogeneous integration \cite{Liu2024}. Finally, $III-V$ platforms can produce efficient phase shifters with active regions based on either bulk semiconductors or quantum wells $(QWs)$ \cite{rahim2021}. Several strategies were explored to improve the performance of phase shifters in bulk semiconductors and $QWs$, which can be applied to $QDs$.

An example is to combine carrier depletion with the change in refractive index induced by the Franz-Keldysh effect in reverse-biased $III-V/Si$ hybrid metal-oxide-semiconductor capacitors used as a photonic phase shifter \cite{8994075}. The combined effect can produce a refractive index change $\Delta n \: = \: 1.18 \times 10^{-3}$. 

A similar optimization strategy is used in \cite{1172859}, where an $III-V$ phase shifter uses n-doped $QWs$ to combine the electrorefraction due to the $QCSE$ with the plasma dispersion effect when the carriers are depleted. The $QCSE$ shifts the absorption of the $QWs$ when an electric field is applied to them \cite{PhysRevLett.53.2173}. A change in absorption inherently induces a change in refractive index, as calculated using the Kramers-Kronig relations, which links absorption $\alpha(\lambda)$ and refractive index $n(\lambda)$ for different wavelengths $\lambda$. The combined effects achieve a refractive index change of $\Delta n$ $\sim 7.8 \times 10^{-4}$ at $100 \: kVcm^{-1}$ around the Urbach tail \cite{1172859}.

In \cite{10.1063/1.2175469}, $QCSE$ and state filling are exploited in an active region with $InAs/In(Ga)As$ $QDs$ and optimized using a numerical model based on the $4 \times 4$ Luttinger-Kohn Hamiltonian. The work optimized the dimensions and shape of cylindrical, conical, pyramidal, and square $QDs$ with equal volumes. The largest predicted refractive index change is $\Delta n \: \sim 1 \times 10^{-3}$ with a material absorption of $3.2 \: cm^{-1}$ at $1240 \: nm$ for the TE mode in pyramidal-shaped $QDs$, as they exhibit a larger Stark shift. The results in \cite{10.1063/1.2175469} report the largest refractive index change in $QDs$, but there is no experimental verification to the best of our knowledge.

An optimization strategy similar to that proposed in \cite{1172859} can be applied to $QDs$ to optimize phase shifters. Abadía's group measured the $QCSE$ in $InAs/In(Ga)As$ $QDs$ with $NID$ and p-doped barriers (a technique known as p-type modulation doping) \cite{Mahoney2022}. Both structures were compared using the $FoM \: = \: \Delta \alpha \cdot \alpha^{-1}(1 \: V)$ for electroabsorption modulators, where $\Delta \alpha$ is the absorption change for a reverse bias voltage swing, and $\alpha(1 \:V)$ is the absorption under an applied reverse bias of $1 \: V$. The p-doped structure outperformed the $NID$ structure due to an additional wavelength shift resulting from the depletion of holes in the ground state, combined with the Stark shift. The sample with $NID$ barriers shows a refractive index change due to the $QCSE$, and the sample with p-doped barriers shows a refractive index change due to the combination of the $QCSE$ and the plasma dispersion effect when carriers are depleted from the $QDs$.

This work compares $\Delta n_{eff}$ in samples similar to those investigated in \cite{Mahoney2022} from $21 \: ^\circ\mathrm{C}$ to $100 \: ^\circ\mathrm{C}$, and a voltage swing of $9 \:V$. The sample with p-doped barriers showed a $\Delta n_{eff}$ of $6.4\times \: - \: 1.5\times$, larger in the low-absorbing wavelength span of the O-band, from $21 \: ^\circ\mathrm{C}$ to $100 \: ^\circ\mathrm{C}$, when compared to the sample with $NID$ barriers. The maximum $\Delta n_{eff}$ is $ \sim 1.7 \times 10^{-4}$ at $1340 \: nm$ $(21 \: ^\circ\mathrm{C})$, $1350 \: nm$ $(50 \: ^\circ\mathrm{C})$, $1365 \: nm$ $(75 \: ^\circ\mathrm{C})$, and $1378 \: nm$ $(100 \: ^\circ\mathrm{C})$. Furthermore, the $FoM = \mid \Delta n_{eff} \mid \cdot \kappa^{-1}(10 \: V)$ was used to compare both samples.

\section{Electrorefraction in Quantum Dots}

To compare $\Delta n_{eff}$, two sets of stacks were employed, one with $NID$ barriers and the other with p-doped barriers. The stacks are described in Table 1 of \cite{Mahoney2022}. The $\Delta n_{eff}$ spectra were calculated by applying the Kramers-Kronig relations to temperature-dependent $\kappa$ spectra measured using the segmented contact method \cite{Mahoney2021}.

\begin{figure}[ht]
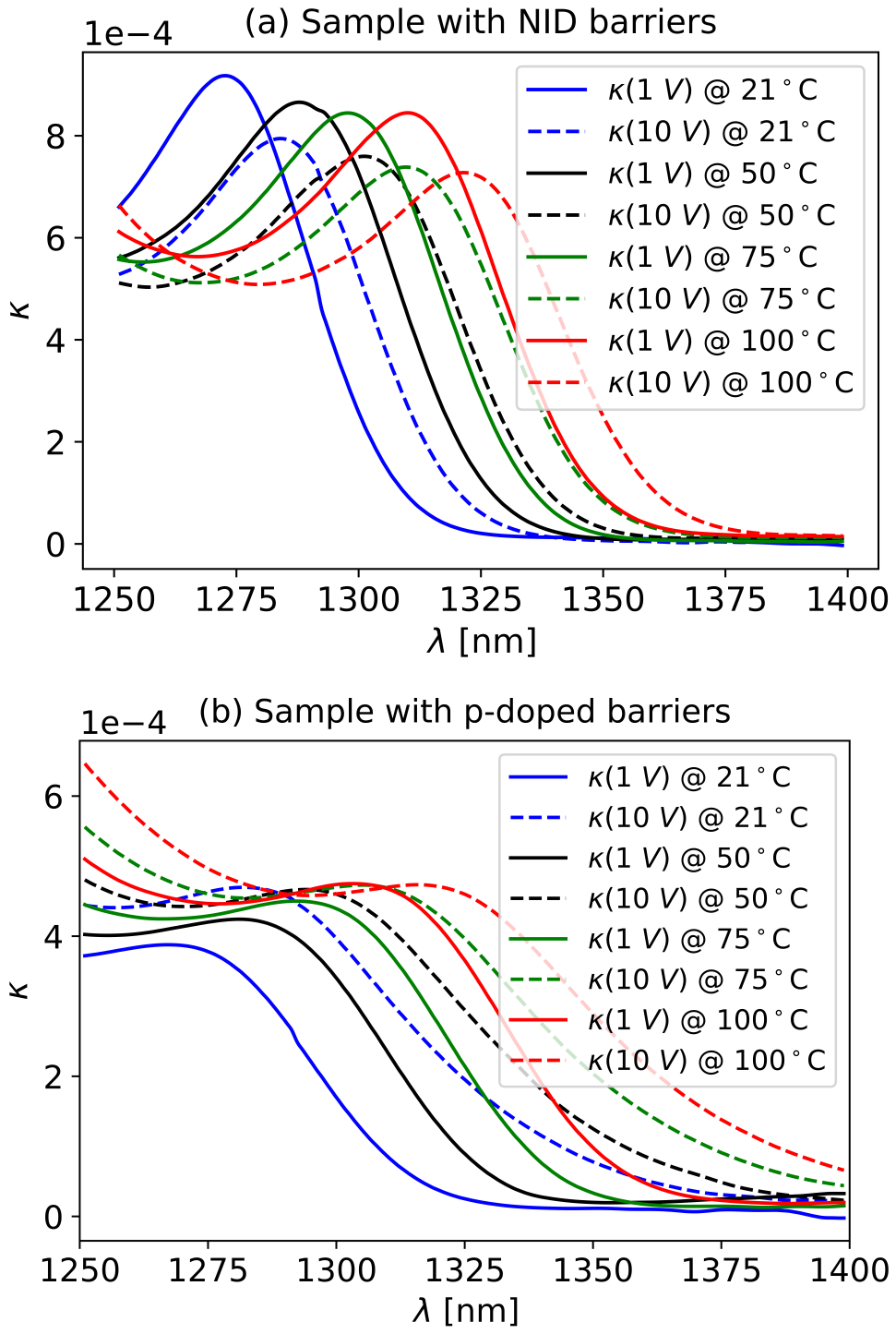

\centering
\includegraphics[width=.75\linewidth]{fig1a.png}\\[0.0em]
\includegraphics[width=.75\linewidth]{fig1b.png}
\caption{Extinction coefficient $\kappa$ spectra for the sample with (a) $NID$ barriers and (b) p-doped barriers.}
\label{fig1}
\end{figure}

The measured extinction coefficient $(\kappa)$ is shown for the $QD$ sample with $NID$ barriers in Fig.~\ref{fig1}(a) and p-doped barriers in Fig.~\ref{fig1}(b). The coefficients were measured for reverse biases of $1 \: V$ and $10 \: V$, and $21 \: ^\circ\mathrm{C}$, $50 \: ^\circ\mathrm{C}$, $75 \: ^\circ\mathrm{C}$, and $100 \: ^\circ\mathrm{C}$, over the wavelength range from $1250 \: nm$ to $1400 \: nm$.

In Fig.~\ref{fig1}(a), the sample with $NID$ barriers exhibits a peak in the $\kappa$ spectra at the $QD$'s ground-state wavelength transition wavelength of $1273 \:nm$ at $21 \: ^\circ\mathrm{C}$. As the temperature increases, the extinction coefficient's peak shifts to longer wavelengths and decreases from $\kappa \: = \: 9.18 \times 10^{-4}$ at $21 \: ^\circ\mathrm{C}$ to $\kappa \: = \: 8.45 \times 10^{-4}$ at $100 \: ^\circ\mathrm{C}$ at a reverse bias of $1 \: V$. The decrease in the peak is less pronounced for a reverse bias voltage of $10 \: V$.

As shown in Fig.~\ref{fig1}(b), the stack with the p-doped barriers does not exhibit a peak in $\kappa$ at the $QD$ ground-state wavelength. The absence of the peak is due to the presence of holes in the $QDs$' valence ground state that hinder electron excitation from the valence ground state to the conduction ground state \cite{Mahoney2022}. The holes drifted from the p-doped barrier near the $QDs$ to the top of the valence ground state. In the sample with p-doped barriers, the extra holes in the active region have a small impact on the increase in $\kappa$ due to the small volume they occupy in the p-doped well.

Similarly to the sample with $NID$ barriers, the peak of the extinction coefficient shifts to longer wavelengths for reverse biases of $1 \: V$ and $10 \: V$ as temperature increases from $21 \: ^\circ\mathrm{C}$ to $100 \: ^\circ\mathrm{C}$. The increase in the $\kappa$ peak with temperature is particularly pronounced for a reverse bias voltage of $1 \: V$, and it increases from $\kappa \: = \: 3.8 \times 10^{-4}$ at $21 \: ^\circ\mathrm{C}$ to $\kappa \: = \: 4.7 \times 10^{-4}$ at $100 \: ^\circ\mathrm{C}$. On the other hand, the peak remains almost constant for a reverse bias of $10 \: V$ across the temperature range from $21 \: ^\circ\mathrm{C}$ to $100 \: ^\circ\mathrm{C}$.

The Kramers-Kronig relations were applied to the measured $\kappa$ spectra to estimate $\Delta n_{eff}$ \cite{deL.Kronig:26},

\begin{equation}
\
\Delta n(\lambda)=
\frac{2}{\pi}\,
\mathcal{P}
\int_0^\infty
\frac{\Delta k(\lambda')}
{\lambda'\left[1-\left(\frac{\lambda'}{\lambda}\right)^2\right]}
\,d\lambda'
\
\label{eq:kramers_kronig}
\end{equation}

\begin{figure}[ht]
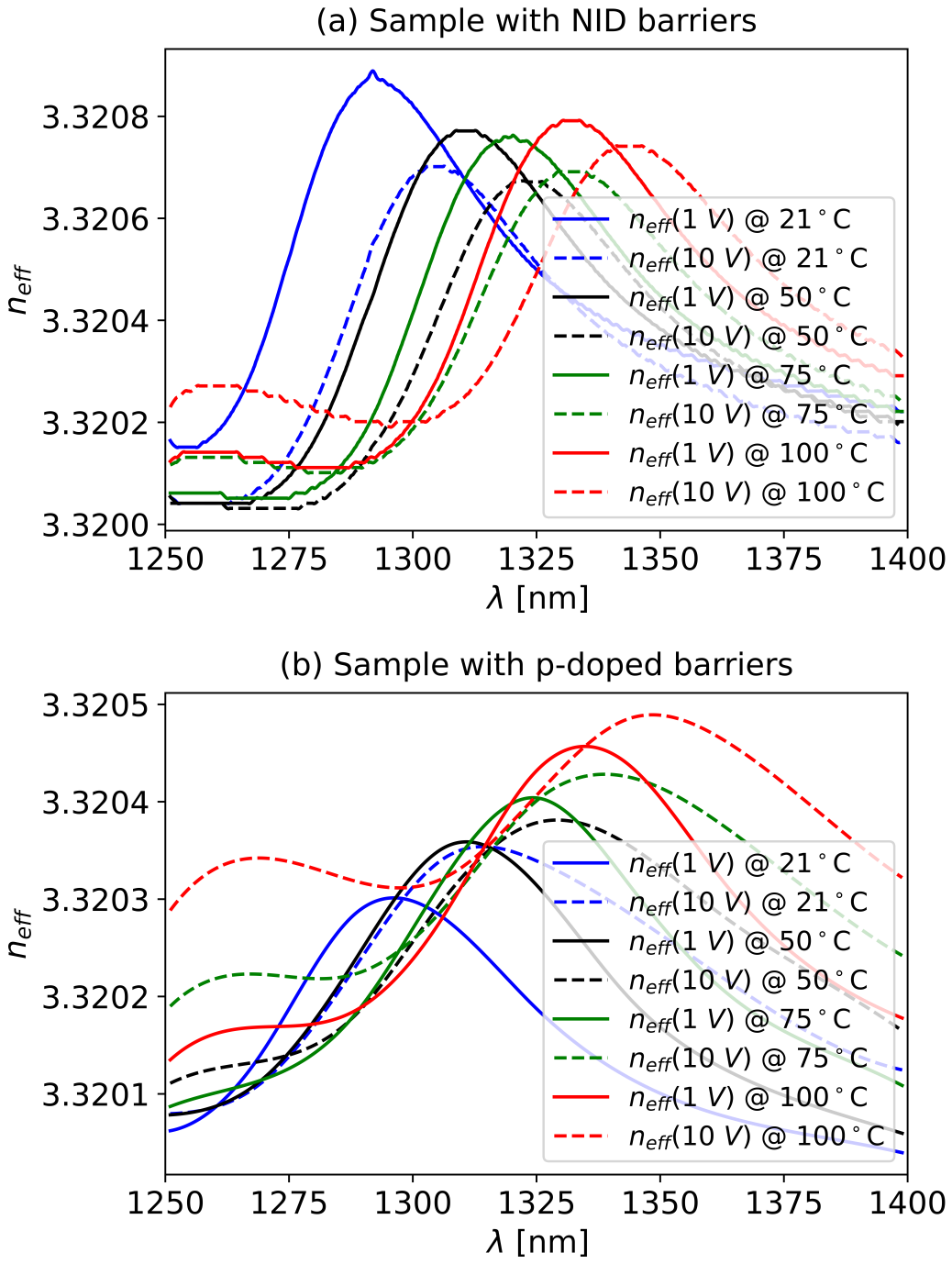

\centering
\includegraphics[width=.8\linewidth]{fig2a.png}\\[0.0em]
\includegraphics[width=.8\linewidth]{fig2b.png}
\caption{Effective index $n_{eff}$ spectra for the sample with (a) $NID$ barriers and (b) p-doped barriers.}
\label{fig2}
\end{figure}

The effective indices were calculated using ~\eqref{eq:kramers_kronig} and the extinction coefficients presented in Fig.~\ref{fig1} for the sample with $NID$ barriers in Fig.~\ref{fig2}(a) and p-doped barriers in Fig.~\ref{fig2}(b). The effective index in the sample with $NID$ barriers exhibits a peak for both $1 \: V$ and $10 \: V$ reverse biases, and it decreases approximately $\sim 9.6 \times 10^{-5}$ from $21 \: ^\circ\mathrm{C}$ to $100 \: ^\circ\mathrm{C}$, as shown in Fig.~\ref{fig2}(a). The peak shifts $\Delta\lambda \sim 38.6 \: nm$ in the same temperature range. As shown in Fig.~\ref{fig2}(b), $n_{eff}$ in the sample with p-doped barriers exhibits a peak for both $1 \: V$ and $10 \: V$ that increases with temperature from $21 \: ^\circ\mathrm{C}$ to $100 \: ^\circ\mathrm{C}$ by approximately $\sim 4 \times 10^{-5}$. The peak shifts $\Delta\lambda \sim 38.1 \: nm$, similarly to the sample with $NID$ barriers, for the same temperature range, indicating that the main contribution to the shift is due to a temperature-induced shift of the ground-state transition energy.

There is another shift when the reverse bias voltage is increased from $1 \: V$ to $10 \: V$ at the same temperature. The shift of the peak of the sample with $NID$ barriers at $21 \: ^\circ\mathrm{C}$ is $\Delta\lambda \sim \: 11.3 \: nm$, as shown in Fig.~\ref{fig2}(a). The shifts at the other temperatures are $\Delta\lambda \sim \: 13.3 \: nm$ $(50 \: ^\circ\mathrm{C})$, $\Delta\lambda \sim \: 9.4 \: nm$ $(75 \: ^\circ\mathrm{C})$, and $\Delta\lambda \sim \: 10.8 \: nm$ $(100 \: ^\circ\mathrm{C})$. The shift in the sample with $NID$ barriers is related to the Stark shift associated with the $QCSE$.

Similarly, the sample with p-doped barriers exhibits a wavelength shift of approximately $\Delta\lambda \sim \: 18 \: nm$ $(21 \: ^\circ\mathrm{C})$, $\Delta\lambda \sim \: 18.3 \: nm$ $(50 \: ^\circ\mathrm{C})$, $\Delta\lambda \sim \: 14.5 \: nm$ $(75 \: ^\circ\mathrm{C})$, and $\Delta\lambda \sim \: 13.6 \: nm$ $(100 \: ^\circ\mathrm{C})$, as shown in Fig.~\ref{fig2}(b). The shift in the sample with p-doped barriers is related to the Stark shift and the depletion of holes from the top of the valence ground state, which allows the absorption of photons at longer wavelengths.

\begin{figure}[ht]
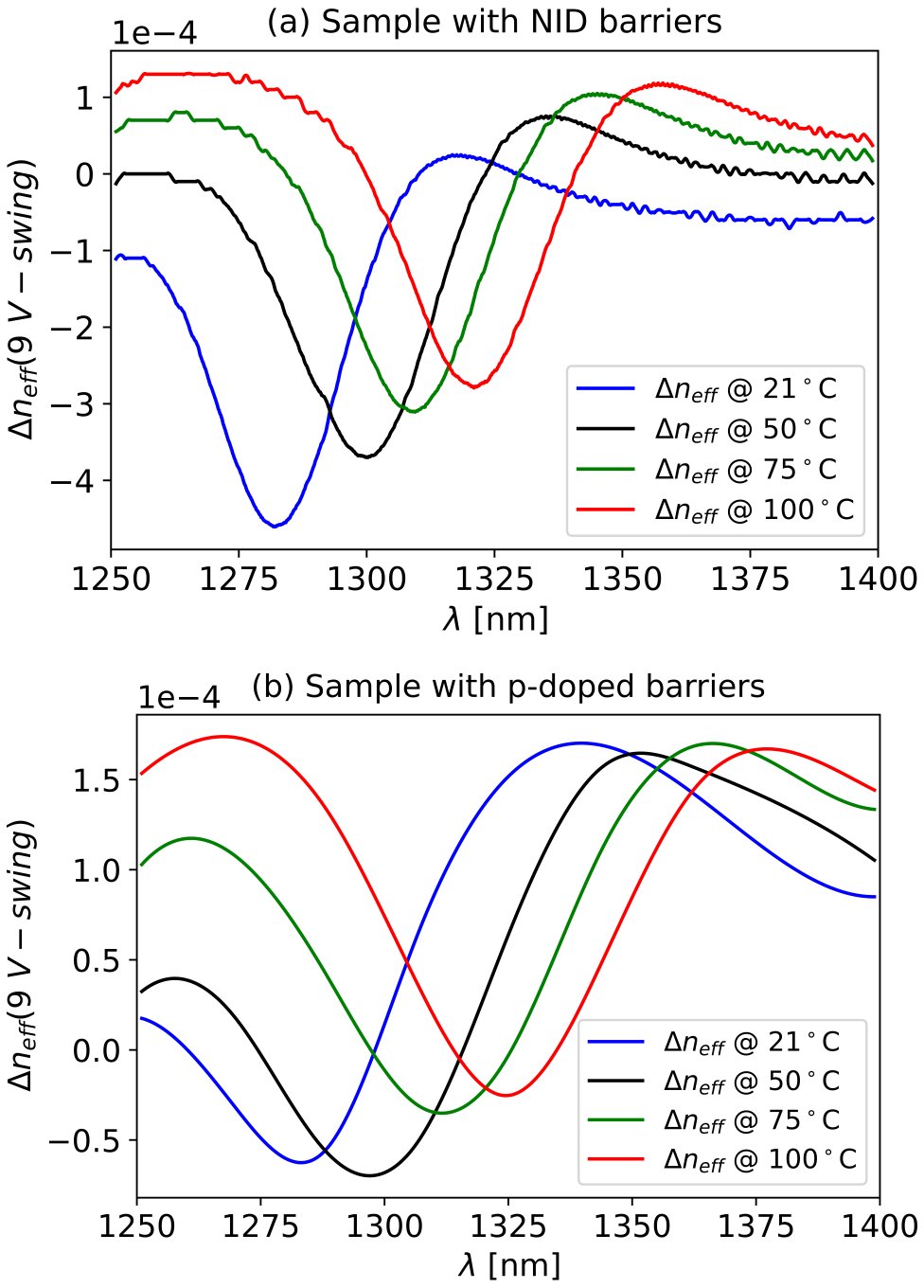

\centering
\includegraphics[width=.75\linewidth]{fig3a.png}\\[0.0em]
\includegraphics[width=.75\linewidth]{fig3b.png}
\caption{Effective index change $\Delta n_{eff}$ spectra for the sample with (a) $NID$ barriers and (b) p-doped barriers.}
\label{fig3}
\end{figure}

A large change in the effective index increases the efficiency of a phase shifter. In this work, the change in the effective index $\Delta n_{eff}$ is defined as $\Delta n_{eff} = n_{eff}(10 \: V) - n_{eff}(1 \: V)$. To mitigate the capacitance penalty, a reverse pre-bias of $1 \: V$ was selected \cite{8599134}. Fig.~\ref{fig3} presents the $\Delta n_{eff}$ calculated using the values shown in Fig.~\ref{fig2}. The largest effective index change in the stack with $NID$ barriers is $\Delta n_{eff} \: = \: -4.6 \times 10^{-4}$ at $1282 \: nm$ and $21 \: ^\circ\mathrm{C}$, as shown in Fig.~\ref{fig3}(a). The maximum change occurs at a wavelength where the $QDs$ are absorbing and the absorption is $\alpha \: = 337 \: dBcm^{-1}$ $(\kappa = 7.92 \times 10^{-4})$. The maximum effective index change shifts with temperature and drops from $\Delta n_{eff} \: = \: -4.6 \times 10^{-4}$ at $1282 \: nm$ to $\Delta n_{eff} \: = \: -2.79 \times 10^{-4}$ at $1320 \: nm$. The maximum shifts at a constant rate of $0.48 \: nm^\circ\mathrm{C}^{-1}$.

As shown in Fig.~\ref{fig3}(b), the sample with p-doped barriers exhibits a maxima in the low-absorbing region of the spectrum that shifts with temperature from $21 \: ^\circ\mathrm{C}$ to $100 \: ^\circ\mathrm{C}$. The maximum is $\Delta n_{eff} \: = \: 1.7 \times 10^{-4}$ at $1340 \: nm$ and $21 \: ^\circ\mathrm{C}$. The absorption is $\alpha \: = \: 5 \: dBcm^{-1}$ $(\kappa = 1.2 \times 10^{-5})$. The peak value decreases to $\Delta n_{eff} \: = \: 1.64 \times 10^{-4}$ at $50 \: ^\circ\mathrm{C}$ while its wavelength shifts to $1351 \: nm$. Similarly, $\Delta n_{eff} \: = \: 1.7 \times 10^{-4}$ at $75 \: ^\circ\mathrm{C}$ and $100 \: ^\circ\mathrm{C}$ at $1366 \: nm$ and $1377 \: nm$, respectively. The maximum shifts at a constant rate of $0.48 \: nm^\circ\mathrm{C}^{-1}$.

Overall, the largest effective index change is $\Delta n_{eff} \: = \: -4.6 \times 10^{-4}$ in the sample with $NID$ barriers. However, this occurs in the absorbing part of the spectrum. In the low-absorbing part of the spectrum, the sample with p-doped barriers showed a $6.9\times \: - \: 4.5\times$ improvement in $\Delta n_{eff}$ at $1340 \: nm$ $(21 \: ^\circ\mathrm{C})$ and $1353 \: nm$ $(50 \: ^\circ\mathrm{C})$, and about $3.15\times \: - \: 2.2\times$ at $1367 \: nm$ $(75 \: ^\circ\mathrm{C})$ and $1378 \: nm$ $(100 \: ^\circ\mathrm{C})$, respectively, relative to the sample with $NID$ barriers. The improvement in $\Delta n_{eff}$ in the sample with p-doped barriers in the low-absorbing part of the spectrum may be attributed to the combined effects of the $QCSE$ and carrier depletion, similarly to \cite{1172859}.

\begin{figure}[ht]
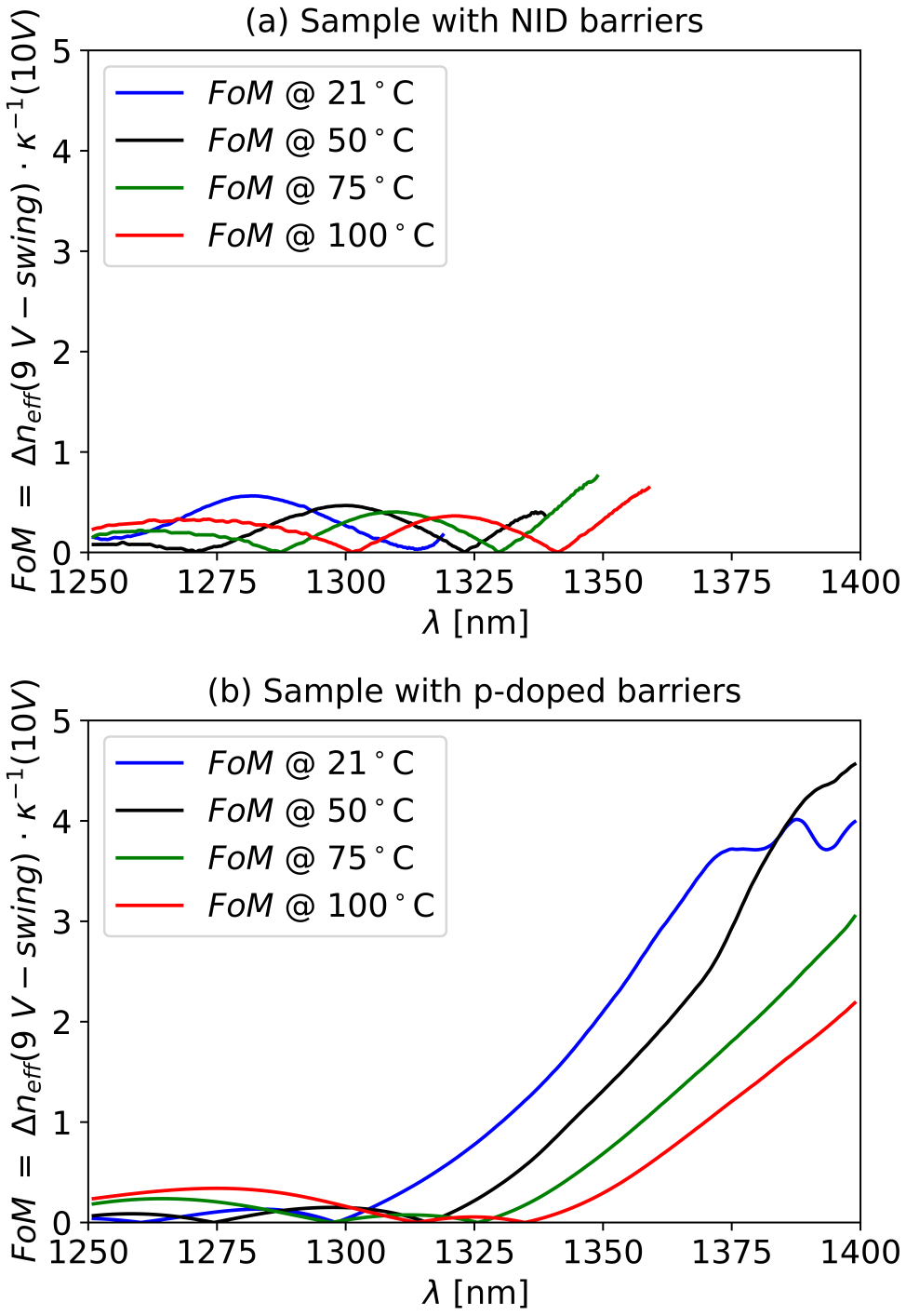

\centering
\includegraphics[width=.75\linewidth]{fig4a.png}\\[0.0em]
\includegraphics[width=.75\linewidth]{fig4b.png}
\caption{Figure of merit $FoM = \mid \Delta n_{eff} \mid \cdot \kappa^{-1}(10 \: V)$ spectra for the sample with (a) $NID$ barriers and (b) p-doped barriers.}
\label{fig4}
\end{figure}

To compare which stack performs better for phase shifters, both samples were compared using the $FoM = \mid \Delta n_{eff} \mid \cdot \kappa^{-1}(10 \: V)$. A larger $FoM$ means a more efficient phase shifter with a larger $\Delta n_{eff}$ and lower optical losses. Figure~\ref{fig4} was generated using the data in Fig.~\ref{fig1} and Fig.~\ref{fig3}. Figure~\ref{fig4}(a) shows the $FoM$ of the sample with $NID$ barriers, and Fig.~\ref{fig4}(b) shows that of the sample with p-doped barriers. For wavelengths in the transparent region, the $FoM$ was calculated for $\Delta n_{eff}$ larger than $0.5 \times 10^{-4}$.
 
The sample with p-doped barriers has a $FoM$ larger than $\sim2.2\times$ for wavelengths over $1340 \: nm$ when compared to the sample with $NID$ barriers, as shown in Fig.~\ref{fig4}. 

The improved performance observed can be attributed to several factors. As shown in Fig.~\ref{fig1}, the material absorption $\kappa$ is higher for the sample with $NID$ barriers for all temperatures and reverse bias voltages of $1 \: V$ and $10 \: V$. Only the material absorption contribution to the insertion loss was considered, since both configurations are expected to experience similar waveguide losses.

The absence of a ground-state absorption peak in the sample with p-doped barriers is due to holes in the $QD$ valence ground state from the nearby p-doped barrier. The holes prevent the excitation of electrons to the conduction ground state \cite{Mahoney2022}. The extinction coefficient in the sample with p-doped barriers increases with temperature from $\kappa \: = 3.8 \times 10^{-4}\: $ $(21 \: ^\circ\mathrm{C})$ to $\kappa \: = 4.7 \times 10^{-4} \: $ $(100 \: ^\circ\mathrm{C})$, while it decreases from $\kappa \: = 9.1 \times 10^{-4}\: $ $(21 \: ^\circ\mathrm{C})$ to $\kappa \: = 8.4 \times 10^{-4} \: $ $(100 \: ^\circ\mathrm{C})$ in the sample with the NID barrier. However, the extinction coefficient in the sample with p-doped barriers remains smaller for all temperatures and reverse bias voltages. 

Another factor that leads to a better $FoM$ in the sample with p-doped barriers is the extra shift due to the depletion of holes from the top of the valence ground state, which is added to the Stark shift. This extra shift causes the $\Delta n_{eff}$ at a fixed temperature to move at longer wavelengths further away from the Ubrach tail when compared to the sample with $NID$ barriers. This extra spectral shift leads to a larger $FoM$, due to a better balance between the effective index change, $\Delta n_{eff}$, and the material absorption, $\kappa$.

The use of p-type modulation doping was recently demonstrated to improve the performance of $QDs$ for electroabsorption modulators \cite{Mahoney2022}. This research shows that by p-doping the barriers of a $QD$ stack by $5 \times 10^{17} \: cm^{-3}$, the performance of $QDs$ for electrorefraction modulation can be improved. The use of n-type modulation doping or co-doping, which are widely used in $QD$ lasers, should also be assessed for modulators and photodetectors.

\section{Conclusion}
We have compared electrorefraction in $InAs/In(Ga)As$ $QDs$ with $NID$ and p-doped barriers, and compared their suitability for photonic phase shifters for the first time. The p-doped structure exhibited a $2.2\times \: - \: 6.8\times$ enhancement in $\Delta n_{eff}$ within the low-absorbing O-band region from $21 \: ^\circ\mathrm{C}$ to $100 \: ^\circ\mathrm{C}$. Furthermore, the $FoM$ improved by more than $2.2\times$ for wavelengths over $1340 \: nm$ compared to the sample with $NID$ barriers. These results establish p-type modulated $InAs/In(Ga)As$ $QDs$ for efficient phase shifters.

\section{Funding}
[EP/X011917/1], [EP/Y00082X/1]

\section*{Disclosures}
The authors declare no conflicts of interest.

\bibliography{references}

\begin{thebibliography}{10}
\newcommand{\enquote}[1]{``#1''}

\bibitem{rahim2021}
A.~Rahim, A.~Hermans, B.~Wohlfeil, \emph{et~al.}, \enquote{Taking silicon photonics modulators to a higher performance level: state-of-the-art and a review of new technologies,} {\protect\JournalTitle{Advanced Photonics}} \textbf{3}, 024003--024003 (2021).

\bibitem{witzens2018high}
J.~Witzens, \enquote{High-speed silicon photonics modulators,} {\protect\JournalTitle{Proceedings of the IEEE}} \textbf{106}, 2158--2182 (2018).

\bibitem{Powell2022}
K.~Powell, L.~Li, A.~Shams-Ansari, \emph{et~al.}, \enquote{Integrated silicon carbide electro-optic modulator,} {\protect\JournalTitle{Nature Communications}} \textbf{13}, 1851 (2022).

\bibitem{10.1063/5.0052700}
P.~Kaur, A.~Boes, G.~Ren, \emph{et~al.}, \enquote{Hybrid and heterogeneous photonic integration,} {\protect\JournalTitle{APL Photonics}} \textbf{6}, 061102 (2021).

\bibitem{Wei2023}
W.-Q. Wei, A.~He, B.~Yang, \emph{et~al.}, \enquote{Monolithic integration of embedded iii-v lasers on soi,} {\protect\JournalTitle{{Light: Science \& Applications}}} \textbf{12}, 84 (2023).

\bibitem{10.1063/1.5021345}
J.~C. Norman, D.~Jung, Y.~Wan, and J.~E. Bowers, \enquote{Perspective: The future of quantum dot photonic integrated circuits,} {\protect\JournalTitle{APL Photonics}} \textbf{3}, 030901 (2018).

\bibitem{doi:10.1021/acsphotonics.1c00707}
C.~Shang, Y.~Wan, J.~Selvidge, \emph{et~al.}, \enquote{Perspectives on advances in quantum dot lasers and integration with si photonic integrated circuits,} {\protect\JournalTitle{ACS Photonics}} \textbf{8}, 2555--2566 (2021).

\bibitem{Wan2017}
Y.~Wan, Z.~Zhang, R.~Chao, \emph{et~al.}, \enquote{Monolithically integrated inas/ingaas quantum dot photodetectors on silicon substrates,} {\protect\JournalTitle{Optics Express}} \textbf{25}, 27715 (2017).

\bibitem{8626440}
J.~Duan, H.~Huang, B.~Dong, \emph{et~al.}, \enquote{1.3- $\mu$ m reflection insensitive inas/gaas quantum dot lasers directly grown on silicon,} {\protect\JournalTitle{IEEE Photonics Technology Letters}} \textbf{31}, 345--348 (2019).

\bibitem{Mahoney2022}
J.~Mahoney, M.~Tang, H.~Liu, and N.~Abadía, \enquote{Measurement of the quantum-confined stark effect in inas/in(ga)as quantum dots with p-doped quantum dot barriers,} {\protect\JournalTitle{Optics Express}} \textbf{30}, 17730 (2022).

\bibitem{Liu2024}
J.~Liu, L.~Qu, W.~Wu, \emph{et~al.}, \enquote{Lithium niobate thin film electro-optic modulator,} {\protect\JournalTitle{Nanophotonics}} \textbf{13}, 1503--1508 (2024).

\bibitem{8994075}
Q.~Li, C.~P. Ho, S.~Takagi, and M.~Takenaka, \enquote{Optical phase modulators based on reverse-biased iii-v/si hybrid metal-oxide-semiconductor capacitors,} {\protect\JournalTitle{IEEE Photonics Technology Letters}} \textbf{32}, 345--348 (2020).

\bibitem{1172859}
R.~Prasanth, J.~Haverkort, and J.~Wolter, \enquote{Compact polarization-independent mach-zehnder space switch combining carrier depletion and the quantum confined stark effect,} {\protect\JournalTitle{IEEE Journal of Quantum Electronics}} \textbf{39}, 379--383 (2003).

\bibitem{PhysRevLett.53.2173}
D.~A.~B. Miller, D.~S. Chemla, T.~C. Damen, \emph{et~al.}, \enquote{Band-edge electroabsorption in quantum well structures: The quantum-confined stark effect,} {\protect\JournalTitle{Phys. Rev. Lett.}} \textbf{53}, 2173--2176 (1984).

\bibitem{10.1063/1.2175469}
R.~Prasanth, \enquote{Electroabsorption and electrorefraction in inas/gaas and inas/inp quantum dots,} {\protect\JournalTitle{Journal of Applied Physics}} \textbf{99}, 054501 (2006).

\bibitem{Mahoney2021}
J.~Mahoney, , and N.~Abadía, \enquote{Qcse and carrier blocking in p-modulation doped inas/ingaas quantum dots,} in \emph{Conference on Lasers and Electro-Optics,}  (Optica Publishing Group, 2021), p. JTu3A.167.

\bibitem{deL.Kronig:26}
R.~de~L.~Kronig, \enquote{On the theory of dispersion of x-rays,} {\protect\JournalTitle{J. Opt. Soc. Am.}} \textbf{12}, 547--557 (1926).

\bibitem{8599134}
S.~A. Sobhani, B.~J. Stevens, N.~Babazadeh, \emph{et~al.}, \enquote{Proposal for common active 1.3- $\mu$ m quantum dot electroabsorption modulated dfb laser,} {\protect\JournalTitle{IEEE Photonics Technology Letters}} \textbf{31}, 419--422 (2019).

\end{thebibliography}

\bibliographyfullrefs{references}


\ifthenelse{\equal{\journalref}{aop}}{%
\section*{Author Biographies}
\begingroup
\setlength\intextsep{0pt}
\begin{minipage}[t][6.3cm][t]{1.0\textwidth} 
  \begin{wrapfigure}{L}{0.25\textwidth}
    \includegraphics[width=0.25\textwidth]{john_smith.eps}
  \end{wrapfigure}
  \noindent
  {\bfseries John Smith} received his BSc (Mathematics) in 2000 from The University of Maryland. His research interests include lasers and optics.
\end{minipage}
\begin{minipage}{1.0\textwidth}
  \begin{wrapfigure}{L}{0.25\textwidth}
    \includegraphics[width=0.25\textwidth]{alice_smith.eps}
  \end{wrapfigure}
  \noindent
  {\bfseries Alice Smith} also received her BSc (Mathematics) in 2000 from The University of Maryland. Her research interests also include lasers and optics.
\end{minipage}
\endgroup
}{}
\end{document}